# Universal properties of dense Feshbach resonance spectra

I.A. Pyrkh[1,2], G.V. Subbotin[1,2], D.A. Kumpilov[1], A.E. Rudnev[1,2], I.S. Cojocaru[1,3], V.A. Khlebnikov[1], P.A. Aksentsev[1,2], A.M. Ibrahimov[1,2], A.D. Raskatov[1,2], A.K. Zykova[1], D.A. Pershin[1], V.V. Tsyganok[1], A.V. Akimov[1,3]

*[1]Russian Quantum Center, Bolshoy Boulevard 30, building 1, Skolkovo, 121205, Russia*

*[2]Moscow Institute of Physics and Technology, Institutskii pereulok 9, Dolgoprudny, Moscow Region 141701, Russia*

*[3]PN Lebedev Institute RAS, Leninsky Prospekt 53, Moscow, 119991, Russia*

*Email: a.akimov@rqc.ru*

Interatomic interactions are essential for exploring fundamental physics and developing next-generation quantum technologies. Magnetic Feshbach resonances allow these interactions to be tuned via modification of the scattering length, but resonances, especially in the case of lanthanides, are quite difficult to predict theoretically. This motivates a statistical approach to analysis of the resonance properties. We show that scattering lengths sampled across a dense Feshbach spectrum follow a Cauchy law. We develop an analytical random-phase multichannel quantum defect theory (MQDT) model that describes how the parameters of this distribution vary from one interaction potential to another. Average estimates of Cauchy median and half-width are both equal to the mean van der Waals scattering length, $\overline{a}$, and depend only on the long-range van der Waals interaction $C_6 / r^6$, but not on the usually unknown short-range potential. Estimation for average width of the resonances is 1/4 of the resonance spacing, same for all species. The precision of these estimations increases with the effective number of collision channels. We test these predictions in coupled-channel calculations for $^{168}Er$ and $^{169}Tm$ and measured $^{168}Er$ resonance data. Our results explain why for lanthanides the scattering length between the resonances is on the order of 100 a.u. and why most of resonances are narrow with characteristic mean width of about 0.1 G across all lanthanides.

Ultracold atoms have become a powerful platform for exploring fundamental physics and developing next-generation quantum technologies, ranging from high-precision atomic clocks and quantum sensors to quantum simulators [1–6]. Many experiments with ultracold atoms rely on precise control of interatomic interactions. In the ultracold s-wave regime the interaction between two bosonic atoms is characterized by the scattering length. It can be tuned with an external magnetic field via magnetic Feshbach resonances [7,8]. In the case of collisions between two atoms in the lowest spin-polarized state, the configuration most commonly used in ultracold experiments, $a(B)$ is a real number and in the field window $W = [B_1, B_2]$ containing $N$ overlapping Feshbach resonances takes the form [9]

$$a(B) = a_{bg}(B) - \sum_{j=1}^{N} \frac{R_j}{B - P_j}, \quad R_j = -\lim_{B \to P_j} (B - P_j) a(B). \tag{1}$$

Here $P_j$ is the scattering length pole (position of the resonance $j$), $a_{bg}(B)$ is the field-dependent background scattering length which includes contributions from the poles both outside and inside the field window $W$. The strength $R_j$ is positive for two colliding atoms in the lowest spin-polarized state [7]. An example of $a(B)$ is shown in Fig. 1(a).

Predicting how the scattering length varies with field therefore requires knowing the resonance positions and strengths. However, resonance parameters are extremely sensitive to the short-range details of interatomic Born-Oppenheimer (BO) potentials, making their prediction from ab initio quantum-chemical calculations challenging [10–12]. Instead, interaction potentials are usually parametrized and adjusted to reproduce experimentally observed molecular bound-state and Feshbach resonance spectra [13–17]. Such spectra are calculated using coupled-channel methods with a partial-wave expansion [18,19]. For lanthanides, short-range anisotropic interactions lead to slow convergence of this expansion [20–22]. Together with the large number of spin channels, this makes calculations for even a single potential realization computationally demanding, and fitting a potential to a particular experimental spectrum computationally prohibitive. This motivates a statistical description of the resonance spectrum.

Statistical description was first introduced in nuclear physics by Wigner to explain complex neutron resonance spectra [23]. It laid the foundations of random-matrix theory (RMT) [24,25]. Rather than predicting individual levels, RMT describes correlations between their positions. One of the main predictions of RMT concerns the distribution of spacings between neighboring levels: uncorrelated levels follow Poisson statistics, whereas chaotic spectra in the Gaussian orthogonal ensemble exhibit Wigner–Dyson statistics with level repulsion [24]. In ultracold lanthanide gases, level repulsion has been observed experimentally in the distributions of spacings between magnetic Feshbach resonances in erbium [21], dysprosium [22], and thulium [26]. The statistics of magnetic Feshbach resonance positions have also been investigated through coupled-channel calculations in several atomic systems with anisotropic short-range interactions [27–29].

Extension of RMT to the ultracold atomic scattering therefore gives statistics of positions $P_j$ and strengths $R_j$, the latter should follow chi-squared distribution with $\nu < 1$ degrees of freedom [30]. However, it says nothing about average properties such as mean resonance density $\rho = N / (B_2 - B_1)$ and mean resonance strength $\overline{R} = N^{-1} \sum_{j=1}^{N} R_j$. It also leaves out background scattering length $a_{bg}(B)$.

In this Letter we show that averaging the scattering length (1) over sufficiently many resonances yields a complex quantity

$$\langle a \rangle = \alpha - i\beta = \left| \langle a \rangle \right| e^{-i\pi f_-}. \tag{2}$$

This allows us to show that scattering lengths are Cauchy distributed in the field window with median $\alpha$ and half-width at half-maximum $\beta \approx \pi\rho\overline{R}$. Hence, the $\alpha$ is related to the characteristic value of the scattering length in the dense resonance spectra and the spread of scattering lengths is characterized by mean pole strength. We also show that the fraction of the field where the scattering length is negative, $f_-$ is defined as:

$$f_- \approx \rho N^{-1} \sum_{j=1}^{N} \Delta_j = \rho\overline{\Delta}\ , \tag{3}$$

where $\Delta_j$ is the width of the resonance $j$ defined as the distance between pole $P_j$ and adjacent zero of the scattering length.

We show that, as the effective number of collision channels increases, i.e. the spin structure of the system becomes more complex, the values of $\alpha, \beta$ and $f_-$ become more narrowly distributed between possible short-range potentials. Remarkably, the mean values are universal and solely defined by the long-range van der Waals interaction $C_6 / r^6$ with length scale $\overline{a}$ [10]. Constant $C_6$ can be calculated from atomic spectra using dispersion relation [31] with good precision. In particular, we obtain $\mathbb{E}\left[\alpha / \overline{a}\right] = \mathbb{E}\left[\beta / \overline{a}\right] = 1$ and $\mathbb{E}f_- = \frac{1}{4}$, same for all species. As resonance density $\rho$ is mostly defined by $C_6$ and spin-structure of atoms (see random quantum defect theory (RQDT) model of [22]), this gives an estimate of mean pole strength $\bar{R} \sim \bar{a} / \pi\rho$ and mean width $\bar{\Delta} \sim \dfrac{1}{4\rho}$ without knowledge of the short-range interactions.

We test these predictions in coupled-channel calculations for $^{168}\mathrm{Er}$ and $^{169}\mathrm{Tm}$. We also test whether an estimate derived from measured $^{168}\mathrm{Er}$ resonance data falls within the predicted spread across interaction potentials. These results provide statistical constraints on models of short-range interactions without requiring agreement with individual resonance positions.

In nuclear physics, the so-called «optical» model describes scattering by averaging the scattering amplitude over collision energy [32,33]. Its name reflects the analogy between a complex «optical» potential introduced in the model and a complex refractive index. Following this model, we define the average of $a(B)$ with weight function $w(B; B_0, I)$ centered at $B_0$ with characteristic width $I$ using its analytic continuation just below that axis:

$$\langle a \rangle_w (B_0, I) = \lim_{\varepsilon \to +0} \int\limits_W a(B - i\varepsilon) w(B; B_0, I) dB, \; \int\limits_W w(B; B_0, I) dB = 1. \tag{4}$$

where $W = [B_1, B_2]$ is a field window of length $L = B_2 - B_1$ containing $N$ resonances, with mean density $\rho = N/L$. This prescription retains both the principal-value contribution and the contribution from the resonance poles, producing a complex average even though $a(B)$ is real.

The averaging weight is not unique. In the optical-model description, a suitable average should depend only weakly on its detailed shape and width [34]. We choose a Lorentzian weight

$$w_L(B; B_0, I) = \frac{I}{\pi} \frac{1}{(B - B_0)^2 + I^2} \tag{5}$$

for analytical convenience, since it allows the average to be evaluated by continuation to complex magnetic field [33]. Averaging $a(B)$ with a Lorentzian weight over the entire real axis gives

$$\langle a \rangle_L (B_0, I) = a(B_0 - iI). \tag{6}$$

For a finite field interval, this relation is approximate and requires the omitted tails in (4) to give a negligible contribution. In general, the average (6) depends on both the center $B_0$ and the width $I$. Figures 1(c) and 1(d) illustrate this dependence: for small $I$, the averaged quantities retain pronounced variations with $B_0$, whereas increasing $I$ suppresses these variations and produces a smoother dependence. We focus on field intervals in which the residual variation is sufficiently weak and $\langle a \rangle$ is approximately constant, so it can be written in the form (2) with constant $\alpha, \beta$ (or $|\langle a \rangle|$ and $f_-$). This requires an averaging scale large enough to smooth the resonant structure while remaining within a region of approximately stationary spectral statistics.

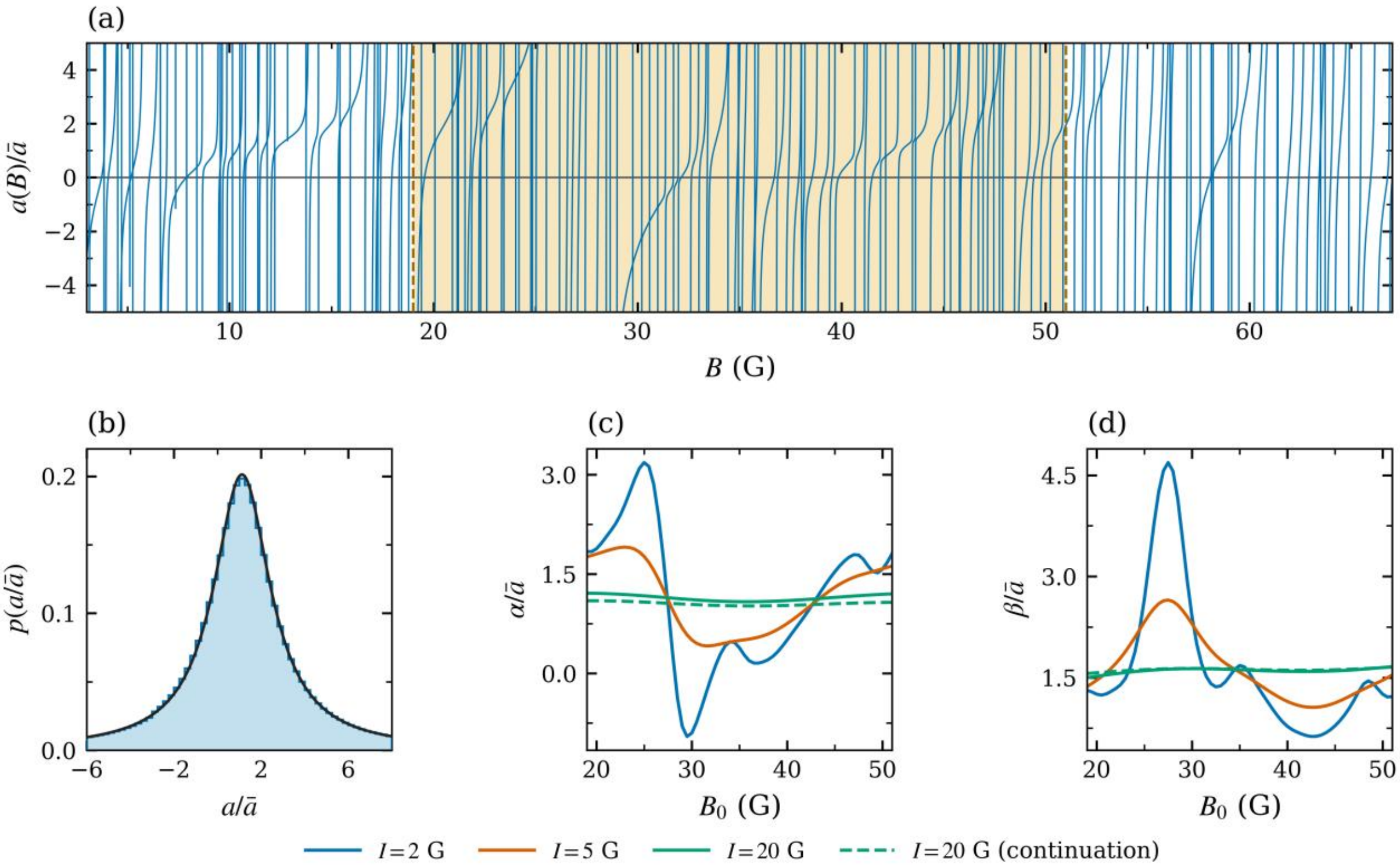

Figure 1. Field averaging for a selected $^{168}Er$ interaction potential. Scattering lengths are normalized by the mean van der Waals scattering length $\bar{a} = 72 a_0$, where $a_0$ is the Bohr radius. (a) Scattering length $a(B)/\bar{a}$ in 3–67 G obtained from coupled-channel calculations. The shaded region and dashed boundaries mark the range of averaging centers, $19 \le B_0 \le 51$ G. (b) Scattering-length density for uniform sampling over 3–67 G and the Cauchy curve (11) with $\alpha/\bar{a} = 1.13$ and $\beta/\bar{a} = 1.58$. (c), (d) Real part $\alpha/\bar{a}$ and negative imaginary part $\beta/\bar{a}$. Solid curves use averages (4) with Lorentzian weight over 3–67 G with half-widths $I$ = 2, 5, and 20 G; the green dashed curve evaluates $a(B_0 - iI)$ at $I$ = 20 G.

Resonant scattering can involve the formation of a quasibound molecule that subsequently dissociates into the entrance channel. The resonant contribution to the elastic scattering amplitude varies rapidly with magnetic field, so field averaging reduces its coherent contribution while retaining a fluctuation contribution to the outgoing elastic flux. For the single open channel scattering matrix $S$ conservation of elastic flux gives

$$\left\langle |S|^2 \right\rangle = |\langle S \rangle|^2 + \left\langle |S - \langle S \rangle|^2 \right\rangle = 1. \tag{7}$$

The first term is the coherent flux and the second is the fluctuation contribution. At threshold, $\langle S \rangle = 1 - 2ik\langle a \rangle + o(k)$, so $1 - |\langle S \rangle|^2 = 4k\beta + o(k)$. Thus $\beta > 0$ measures removal of coherent flux by averaging, rather than physical inelastic loss rate. For a statistically stationary spectrum, averaging over sufficiently many resonances gives:

$$\beta \approx \pi \frac{1}{L} \sum_{j=1}^{N} R_j = \pi\rho \frac{1}{N} \sum_{j=1}^{N} R_j = \pi\rho \overline{R} \ . \tag{8}$$

Therefore, the positive sign of $\beta$ comes from positive slopes in (1).

Consider the distribution of $a(B)$ through its characteristic function:

$$\chi_a(t) = \left\langle e^{-ita(B)} \right\rangle. \tag{9}$$

For $t > 0$, the function $e^{-ita(B)}$ is analytic and bounded in the lower half-plane of $B$ as $\operatorname{Im} a(B) < 0$ from $R_j > 0$. Applying Lorentzian averaging over the entire real axis gives:

$$\chi_a(t) = \left\langle e^{-ita(B)} \right\rangle = e^{-it\langle a \rangle} = e^{-it\alpha - t\beta}. \tag{10}$$

As $a(B)$ is real, we have $\chi_a(-t) = \chi_a(t)*$ so $\chi_a(t) = e^{-it\alpha - |t|\beta}$ for all $t$. By taking inverse Fourier transform we obtain a Cauchy distribution with center $\alpha$ and half-width $\beta$:

$$p(a) = \frac{1}{\pi} \frac{\beta}{(a - \alpha)^2 + \beta^2}. \tag{11}$$

The Cauchy law also governs uniform sampling of the magnetic field. For a stationary and ergodic resonance spectrum, uniform and Lorentzian averages of the characteristic function converge to the same limit as the averaging window is widened [35]. Thus, the distribution of $a(B)$ under uniform field sampling approaches the Cauchy law with the same parameters $\alpha$ and $\beta$. Figure 1(b) compares the uniformly sampled distribution with the Cauchy law obtained from field averaging over the same interval.

Integrating $p(a)$ over $a < 0$ gives the probability of sampling a negative scattering length,

$$f_- = \frac{1}{2} - \frac{1}{\pi} \arctan \frac{\alpha}{\beta} = -\frac{1}{\pi} \arg \langle a \rangle. \tag{12}$$

Under uniform sampling, $f_-$ is the fraction of the field window for which $a(B) < 0$. Each such interval contributes its width $\Delta$, defined as the distance between pole and adjacent zero of the scattering length. This gives $f_- \approx \rho \frac{1}{N} \sum_{j=1}^{N} \Delta_j = \rho \overline{\Delta} > 0$ when edge effects are negligible.

To relate the field-averaged scattering length (2) to the short-range collision dynamics, we use multichannel quantum defect theory (MQDT) [9,36,37]. At threshold, eliminating the closed channels gives an effective boundary condition for the open s-wave entrance channel. We denote the corresponding reflection amplitude by $S^c(B)$. For one open channel $S^c(B) = e^{2i\delta^s(B)}$ with real phase $\delta^s(B)$ containing the resonant field dependence induced by coupling to molecular states. Propagation in the van der Waals reference potential $-C_6 / r^6$ then gives the scattering length [10,37]

$$\frac{a(B)}{\overline{a}} = 1 + \cot(\delta^s(B) - \frac{\pi}{8}) = 1 + i \frac{S^c(B) + e^{i\frac{\pi}{4}}}{S^c(B) - e^{i\frac{\pi}{4}}}, \tag{13}$$

where $\overline{a} = \frac{2\pi}{\Gamma(1/4)^2} \left( \frac{2\mu C_6}{\hbar^2} \right)^{1/4}$, $\mu$ is the reduced mass.

For the pole expansion with a constant real background and positive pole strengths, $S^c(B)$ is analytic and bounded in the lower half of the $B$ plane. The Lorentzian averages (6) of $a(B)$ and $S^c(B)$ over the real axis are therefore obtained by evaluating both functions at $B_0 - iI$. Thus, the same MQDT relation connects $\langle a \rangle$ to the averaged reflection amplitude $S_V$:

$$\frac{\langle a \rangle}{\overline{a}} \equiv F(S_V) = 1 + i \frac{S_V + 1}{S_V - 1}, \quad S_V = e^{-i\frac{\pi}{4}} \langle S^c \rangle. \tag{14}$$

This result can be written in short-range-loss parametrization of Ref. [36] with

$$y = \frac{1 - |S_V|}{1 + |S_V|}. \tag{15}$$

In the present application the effective loss represents reduction of coherent flux by field averaging. In the limit $y \to 1$, $S_V \to 0$, and $\langle a \rangle = \bar{a}(1-i)$ is determined solely by the long-range van der Waals interaction.

For a given interaction potential $\hat{V}$, the field-averaged amplitude $S_V$ determines the center $\alpha_V$ and half-width $\beta_V$ of the scattering-length distribution (11). The complicated coupling among many molecular channels makes it difficult to express $S_V$ in terms of the individual channel phases and interchannel couplings. We therefore consider an ensemble of potentials with the same long-range coefficient $C_6$ and assume that, at each fixed $r = |S_V| < 1$, the phase $\varphi$ of $S_V$ is uniformly distributed. Since $F(S_V) = F(re^{i\varphi})$ is analytic in the unit disk, averaging over the phase gives

$$\frac{1}{2\pi} \int\limits_0^{2\pi} F(re^{i\varphi}) d\varphi = F(0) = 1 - i. \tag{16}$$

This result is independent of $r$, so averaging over its distribution gives

$$\mathbb{E}\alpha = \mathbb{E}\beta = \bar{a}. \tag{17}$$

The distribution of real scattering lengths pooled over field and potentials can be obtained in the same manner as for fields alone. For $t > 0$ we average characteristic function (10) over potential ensemble

$$\mathbb{E}\chi_a(t) = \mathbb{E}e^{-it\langle a \rangle} = \mathbb{E}e^{-it\bar{a}F(s_V)} = e^{-it\bar{a}F(0)} = e^{-it\bar{a}(1-i)}. \tag{18}$$

For all real $t$ ensemble characteristic function is $\mathbb{E}\chi_a(t) = e^{-it\bar{a} - |t|\bar{a}}$, which gives the Cauchy density

$$p_{ens}(a) = \frac{1}{\pi} \frac{\bar{a}}{(a - \bar{a})^2 + \bar{a}^2}. \tag{19}$$

The same Cauchy density follows from the single-channel van der Waals formula of Gribakin and Flambaum [10] when the semiclassical phase is uniformly distributed modulo $\pi$. Integrating this density over $a < 0$ gives the mean value of $f_-$

$$\mathbb{E}f_- = \frac{1}{4}. \tag{20}$$

These ensemble means are independent of the modulus distribution of $S_V$. To estimate the spread between potentials, we adopt the random-phase approximation and write $S_V$ as a weighted sum of contributions with independent phases uniformly distributed over $[0, 2\pi)$:

$$S_V = \sum_{\lambda} w_\lambda e^{i\varphi_\lambda}, \quad \sum_{\lambda} w_\lambda = 1. \tag{21}$$

Under this assumption the phase of $S_V$ is uniformly distributed. Real and imaginary parts of $S_V$ have zero mean and variance:

$$Var(\mathrm{Re}\, S_V) = Var(\mathrm{Im}\, S_V) = \frac{1}{2} \sum_{\lambda} {w_\lambda}^2 = \frac{1}{2N_P}, \tag{22}$$

where $N_P$ is the participation ratio [38]. When many channels contribute and no individual weight dominates, the modulus $|S_V|$ follows Rayleigh distribution:

$$f(r) = 2N_P r e^{-N_P r^2}. \tag{23}$$

To estimate $N_P$, we model the entrance-channel projections onto the $D$ electronic adiabats as a real unit vector uniformly distributed on the sphere, with $w_\lambda = {x_\lambda}^2, x_\lambda = \langle P | \lambda \rangle$. Since $\mathbb{E}\, {x_\lambda}^4 = \frac{3}{D(D+2)}$, this gives:

$$\frac{1}{N_P} = \mathbb{E} \sum_{\lambda=1}^{D} {x_\lambda}^4 = \frac{3}{D+2}. \tag{24}$$

The numbers of electronic adiabats are $D = 49$ for Er and $D = 81$ for Dy [22]. For Tm with nuclear spin $I = \frac{1}{2}$ we neglect the effect of hyperfine structure and take $D = 20$ [39].

For $N_P \gg 1$, typical values of $|S_V|$ are small. Expanding $F(S_V) \approx 1 - i - 2iS_V$ gives Gaussian distributions of $\alpha, \beta$, and $f_-$, centered at their ensemble means, with standard deviations

$$\sigma_\alpha = \sigma_\beta = \bar{a} \sqrt{\frac{2}{N_P}}, \quad \sigma_{f_-} = \frac{1}{\pi \sqrt{N_P}}. \tag{25}$$

With the estimate $N_P = \frac{D+2}{3}$, these expressions predict narrower distributions for species with more electronic adiabats.

**TABLE I.** Ensemble statistics predicted by the random-phase approximation and obtained from coupled-channel calculations. Paired entries give random-phase prediction/coupled-channel result. Parentheses give coupled-channel standard errors in the last quoted digits. For Dy, only random-phase approximation values are shown. The values of $\overline{a}$ are calculated using $C_6$ from [22] for $^{164}Dy$ and from [40] for $^{168}Er$ and $^{169}Tm$.

| **Quantity** | $^{164}\mathbf{Dy}$ | $^{168}\mathbf{Er}$ | $^{169}\mathbf{Tm}$ |
| --- | ---: | ---: | ---: |
| $\overline{a}(a_0)$ | 73.7 | 72.4 | 72 |
| $\mathbb{E}\left(\alpha / \overline{a}\right)$ | 1 | 1 / 1.00(5) | 1 / 1.11(16) |
| $\mathbb{E}\left(\beta / \overline{a}\right)$ | 1 | 1 / 1.17(7) | 1 / 0.86(11) |
| $\mathbb{E}f_-$ | 0.25 | 0.25 / 0.269(10) | 0.25 / 0.23(3) |
| $N_P$ | 27.7 | 17 / 12.8(16) | 7.3 / 3.7(8) |
| $\sigma(\alpha / \overline{a})$ | 0.27 | 0.34 / 0.47(5) | 0.52 / 0.85(13) |
| $\sigma(\beta / \overline{a})$ | 0.27 | 0.34 / 0.63(13) | 0.52 / 0.58(9) |
| $\sigma(f_-)$ | 0.06 | 0.08 / 0.09(1) | 0.12 / 0.18(4) |

We test our predictions using coupled-channel model of [22] for 81 distinct $^{168}Er$ and 30 $^{169}Tm$ interaction potentials of [40] with varied short-range parameters and anisotropy strengths. For each potential, we evaluate $\alpha$, $\beta$, and $f_-$ in the field window 3–67 G.

The results are listed in Table I. The ensemble means for Tm and Er are in reasonable agreement with MQDT random-phase model. Analytical predictions for ensemble variations are expectedly lower, as estimate (24) gives an upper bound for $N_P$. The smaller $N_P$ for Tm compared with Er is qualitatively consistent with the broader distributions expected for fewer contributing electronic adiabats.

Figure 2(a) compares the scattering lengths pooled over field and potentials with the Cauchy density for $^{168}Er$. Figures 2(b–d) compare the distributions of $f_-$, $\alpha$ and $\beta$ with the random-phase model for $^{168}Er$. For each potential, we obtain $S_V$ from the field-averaged scattering length. We find no clear trend in $S_V$ with anisotropy strength over the range studied. Using the second-moment estimate $N_P = [\mathbb{E}|S_V|^2 - |\mathbb{E}S_V|^2]^{-1}$, we obtain all three curves by applying the full MQDT relation (14) to an isotropic complex Gaussian $S_V$ restricted to $|S_V| < 1$. Kolmogorov-Smirnov tests yield $p$ values ranging from 0.38 to 0.76 for all distributions in Figure 2.

To our knowledge, the only experimental work which provides a substantial amount of resonance for averaging with their widths is [21]. It lists 190 $^{168}Er$ resonances in 0-70 G. The list combines pole–zero widths (Z widths) with widths of Gaussian loss features (G widths) arising from trap losses [22,41,42]. We retain both types: the main reconstruction uses the tabulated G widths as proxies for the corresponding scattering-length widths. This is a phenomenological completion of the measured spectrum, since a loss-feature width need not equal a pole–zero separation. The total length of the negative scattering-length intervals gives $f_- = 0.207 \pm 0.035$. Taking only Z widths gives $f_- = 0.177 \pm 0.034$ and is retained only as a sensitivity check. The all-line estimate lies within the spread of individual theoretical realizations [Fig. 2(b)], as expected for an experiment that samples one interaction potential.

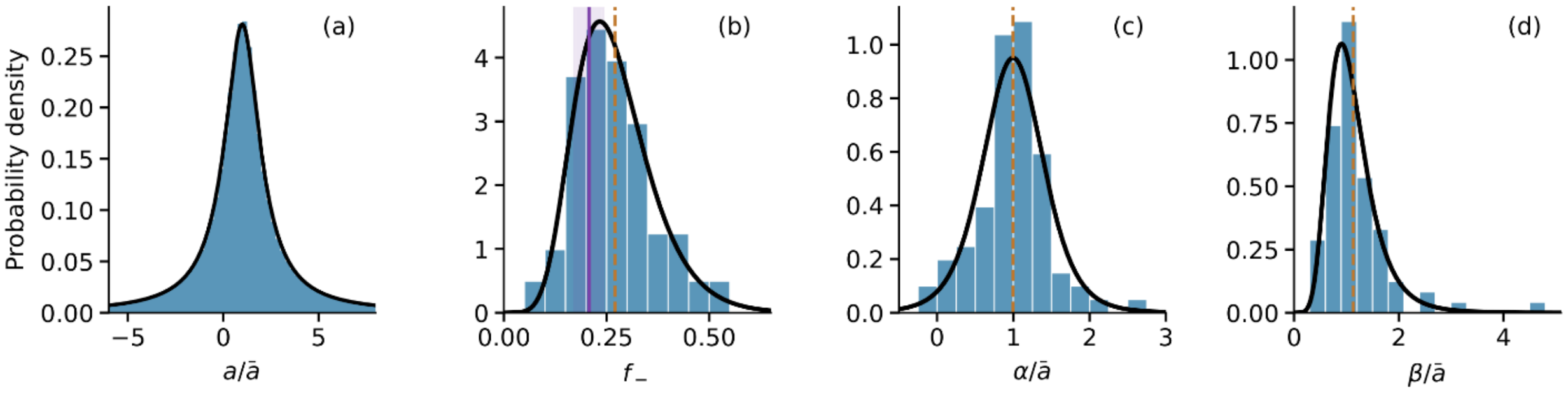

Figure 2. Scattering-length statistics for 81 $^{168}Er$ interaction potentials in 3–67 G. (a) Scattering lengths pooled over field and potentials. The black curve is the Cauchy density with center 0.994 and half-width 1.132. (b–d) Distributions of $f_-$, $\alpha$ and $\beta$. Black curves show the distributions obtained from the random-phase MQDT model. Dashed lines mark the predicted ensemble means. The violet line and band in (b) indicate the experiment-based estimate of $f_-$ and one field-block standard error.

In summary, even when individual Feshbach resonances are difficult to predict, the distribution of scattering lengths across a dense spectrum approaches a Cauchy distribution. Across interaction potentials, the mean parameters of this distribution are defined by the long-range interaction only and are $\mathbb{E}\left[\alpha / \bar{a}\right] = \mathbb{E}\left[\beta / \bar{a}\right] = 1$, while the relative width of the resonances can be estimated as $\mathbb{E}f_- = \frac{1}{4}$. For one potential, the mean pole strength can be estimated as $\bar{R} \sim \bar{a} / \pi\rho$. The variations of $\alpha, \beta$ and $f_-$ between potentials drop with the effective number of channels involved. The forms of the distributions of $\alpha, \beta$ and $f_-$ from coupled-channel calculations agree with our random phase MQDT model. This agreement supports random-phase model as an effective statistical description of mixing among many channels.

Our results explain why for lanthanides the scattering length between the resonances is usually close to the value of $\bar{a}$, on order of 100 $a_0$. Value of $f_-$ suggests why most of resonances are narrow as mean width is around the quarter of mean resonance spacing, which is on the order of 0.5 G, so $\bar{\Delta} \approx 0.1$ G.

## ACKNOWLEDGMENTS

This work was supported by Rosatom in the framework of the Roadmap for Quantum computing (Contract № 868/1759-D dated 3 October 2025).